\pdfoutput=1
\documentclass[conference, a4paper]{IEEEtran}
\IEEEoverridecommandlockouts
\usepackage{cite}
\usepackage{amsmath,amssymb,amsfonts}
\usepackage{algorithm}
\usepackage{algpseudocode}
\algnewcommand{\LineComment}[1]{\State \(\triangleright\) #1}
\usepackage{graphicx}
\usepackage{float}
\usepackage{textcomp}
\usepackage{xcolor}
\usepackage{booktabs}
\usepackage{multirow}

\def\BibTeX{{\rm B\kern-.05em{\sc i\kern-.025em b}\kern-.08em
    T\kern-.1667em\lower.7ex\hbox{E}\kern-.125emX}}

\makeatletter
\def\ps@IEEEtitlepagestyle{%
  \def\@oddhead{\hfil\raisebox{8pt}[0pt][0pt]{\parbox{\textwidth}{\centering\scriptsize\color{black!75} This is the authors' accepted version of the paper published in \textit{2026 IEEE 8th International Conference on Artificial Intelligence Circuits and Systems (AICAS)}, Ha Long, Vietnam, 2026, pp.~285--289. DOI: 10.1109/AICAS69579.2026.11761775.}}\hfil}%
  \def\@evenhead{}%
  \def\@oddfoot{\hfil\raisebox{-6pt}[0pt][0pt]{\parbox{\textwidth}{\centering\scriptsize\color{black!75} \copyright~2026 IEEE. Personal use of this material is permitted. Permission from IEEE must be obtained for all other uses, in any current or future media, including reprinting/republishing this material for advertising or promotional purposes, creating new collective works, for resale or redistribution to servers or lists, or reuse of any copyrighted component of this work in other works.}}\hfil}%
  \def\@evenfoot{}%
}
\makeatother

\begin{document}

\title{Low-Power GELU-Induced Dynamic Precision for Feed-Forward Networks in Transformers}

\author{\IEEEauthorblockN{Kai-Chieh Hsu and Tian-Sheuan Chang}
\IEEEauthorblockA{\textit{Institute of Electronics, National Yang Ming Chiao Tung University,} 
Hsinchu 300093, Taiwan \\
\IEEEauthorblockA{Email: hsukaij.ee11@nycu.edu.tw, tschang@nycu.edu.tw}
}
}
\maketitle

\begin{abstract}
Feed-forward networks (FFNs) consume a massive portion of the computation and memory budget in modern Transformers, yet dynamic mixed-precision techniques tailored to alleviate their overhead remain largely underexplored. Interestingly, the smooth activation functions (e.g., GELU) commonly utilized in FFNs feature low-derivative negative regions that can inherently tolerate larger quantization errors. Exploiting this error attenuation, our dynamic mixed-precision scheme initially evaluates the first FFN linear layer (FFN1) in low precision (INT4), dynamically bypassing high-precision (INT8) computations for partial sums within this error attenuation zone. Furthermore, we extend this mixed-precision approach to the second linear layer (FFN2) by applying low-precision computation to small-magnitude input activations, exploiting the near-zero concentration of GELU outputs. Extensive experiments across GPT-2, Phi-1.5, GPT-J, and Whisper demonstrate the elimination of up to 93\% (FFN1) and 68\% (FFN2) of high-precision computations with negligible or zero accuracy degradation. Leveraging these hardware optimization techniques, our approach achieves substantial energy efficiency and reduces decoding memory access by up to 40\%.
\end{abstract}

\section{Introduction}

Power efficiency is a primary constraint in deploying Large Language Models. Consequently, optimizing Feed-Forward Networks (FFNs)—which consume a massive portion of the parameter and computation budget—has emerged as a prime target for hardware acceleration.

Recent studies attempt to alleviate this bottleneck by artificially erasing negative regions of smooth activations (e.g., GELU) using ReLUfication~\cite{mirzadeh2023} or threshold truncation~\cite{lee2024cats}. However, these sparsity-friendly approximations necessitate expensive retraining and destroy the continuous mathematical characteristics of smooth activations, frequently causing catastrophic accuracy collapse.

Alternatively, dynamic mixed-precision computing offers a powerful solution without destructively altering the activation landscape. This approach is inspired by traditional CNN accelerators~\cite{predictionbase, snapea} that predict and bypass computations of ReLU-truncated negative partial sums—a core hardware philosophy of predicting and bypassing ineffectual computations.

Existing dynamic mixed-precision techniques for Transformers predominantly target the Attention mechanism, switching precision based on probability flatness~\cite{spatten, latte} or numerical magnitude~\cite{Olive}. These approaches fundamentally overlook a crucial optimization opportunity within FFNs: the inherent mathematical error-masking properties of smooth activation functions.

To bridge this gap, we propose a dynamic precision computation scheme tailored for Transformer FFNs, which directly exploits these mathematical characteristics. For the first linear layer (FFN1) that directly precedes GELU-like activations, we observe that while these functions lack absolute zeros, their derivatives asymptotically approach zero in the negative domain. This implies that numerical errors introduced before the activation function are significantly attenuated if the input value falls into this low-derivative region, which we formally define as the error attenuation zone (EAZ). Therefore, we can tolerate higher quantization errors within the EAZ by estimating the inner product using most significant bits (MSBs) at a low precision, dynamically bypassing the least significant bits (LSBs) computation. Furthermore, we extend this mixed-precision approach to the second linear layer (FFN2). Because the outputs of GELU activations are densely concentrated near zero, we apply low-precision operations to these small-magnitude input activations. The main contributions of this work are:

\begin{enumerate}
\item An algorithm exploiting smooth activations' properties for dynamic INT4/INT8 mixed-precision in FFN1, safely bypassing operations within the EAZ without noticeable accuracy degradation.

\item An extension to FFN2, leveraging the near-zero distribution of GELU outputs to process small-magnitude activations in low precision for additional savings.

\item Hardware optimization techniques, including bit-slice fetching for GEMV and dynamic PE gating for GEMM. These techniques translate algorithmic reductions into practical system-level benefits.

\end{enumerate}

\section{Methodology}
\subsection{Error Attenuation and Numerical Distribution}
\begin{figure}[t]
\centering
\includegraphics[width=0.41\textwidth]{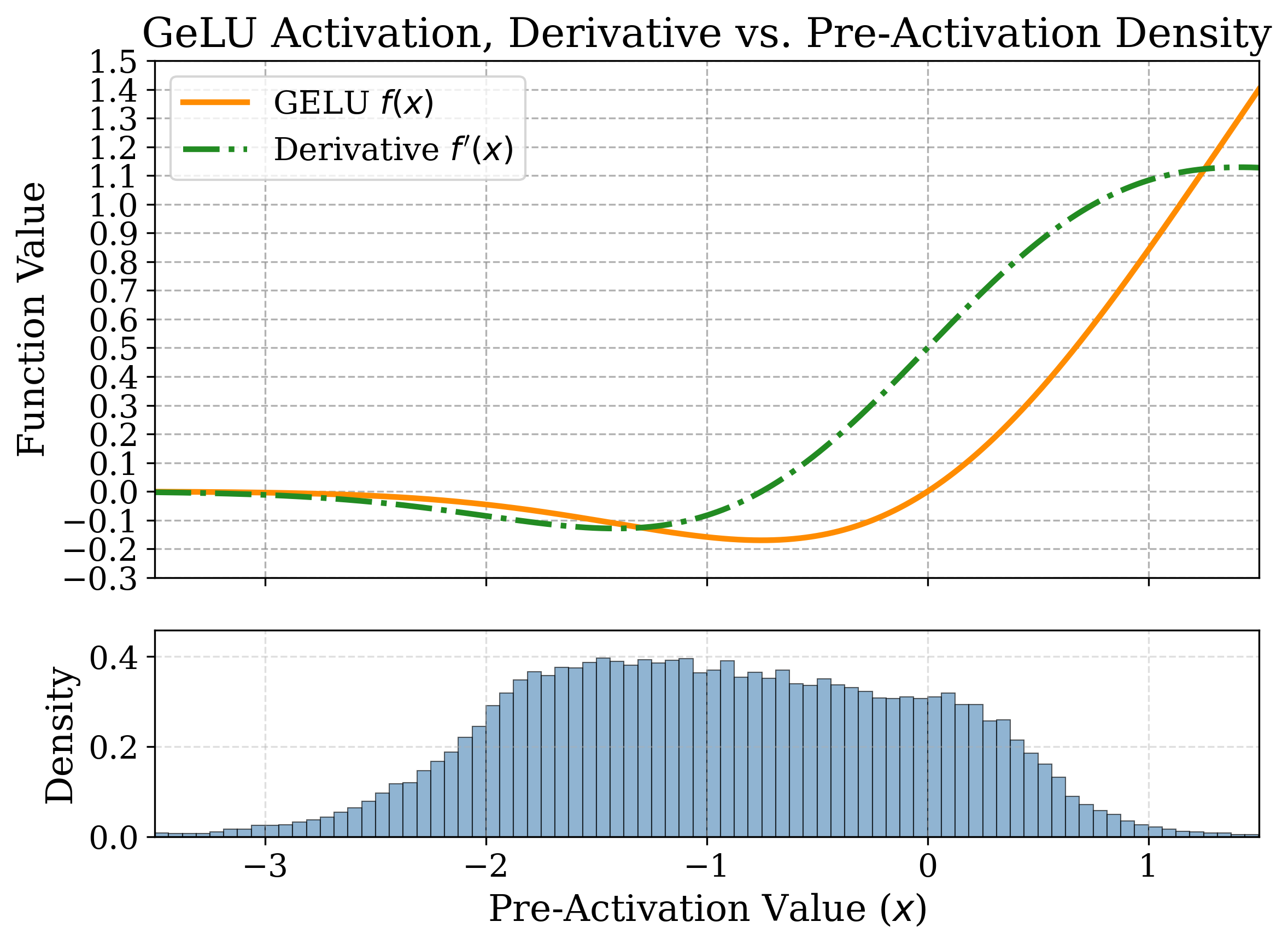}
\caption{Motivation for EAZ-based dynamic precision. (Top) The GELU activation function and its derivative, highlighting the high error-tolerance region. (Bottom) Density distribution of FFN1 pre-activation values, showing that a significant majority of computations naturally fall into this Error Attenuation Zone.}
\label{fig:motivation}
\end{figure}

The core concept of our approach is rooted in the mathematical properties of GELU-like functions and the intrinsic numerical distribution of Transformer layers. As illustrated in Fig. \ref{fig:motivation}, the derivatives of smooth activation functions like GELU asymptotically approach zero in the negative domain. Consequently, if an input value falls into this EAZ, any quantization error introduced by low-precision computations is drastically attenuated and masked after passing through the activation function. For instance, taking GELU as a concrete example, when the pre-activation value $x < -0.5$, its derivative is strictly bounded within $\pm 0.13$. This guarantees that any computational error injected in this region is attenuated by a factor of approximately $7.7\times$.

Furthermore, this mathematical property perfectly aligns with the actual data distribution in modern networks. As shown in Fig. \ref{fig:motivation}, statistical profiling reveals that the pre-activation values generated by the FFN1 layer are predominantly concentrated in the negative region. Crucially, the aforementioned high-attenuation interval ($x < -0.5$) encompasses approximately 70\% of the total numerical distribution. This extensive distribution of values within the EAZ demonstrates the massive potential of our approach: a vast majority of the multiply-accumulate operations can safely utilize a low-precision datapath without degrading the final model accuracy.

\subsection{Dynamic Precision Algorithm}
In Transformer architectures, the FFN1 produces the pre-activation values. Targeting this specific layer, we decompose the standard 8-bit integer (INT8) multiply-accumulate (MAC) operations into two stages: a low-precision stage and a residual high-precision stage. We define the base low precision as INT4 $\times$ INT4.
First, the inner product is estimated using only the MSBs of the weights and activations. This INT4 output is then compared against a predefined threshold. If the value is strictly less than the threshold, the result is deemed to be in the safe EAZ, and we directly feed this low-precision result into the activation function, entirely skipping the LSB computations. If the value exceeds the threshold, the system fetches the remaining LSBs and evaluates the missing partial products. These residuals recover the exact full-precision inner product $\mathbf{x} \mathbf{w}$. This vector-level conditional execution for each scalar output is summarized in Algorithm \ref{alg:dynamic_mac}.

\begin{algorithm}[t]
\caption{GELU-Induced Dynamic Precision Inner Product (FFN1)}
\label{alg:dynamic_mac}
\begin{algorithmic}[1]
\Require Weight vector $\mathbf{w}$, Activation vector $\mathbf{x}$, Threshold $\tau_{FFN1}$
\Ensure Scalar output $y$
\State Split $\mathbf{w}$ into $\mathbf{w}_{MSB}$, $\mathbf{w}_{LSB}$
\State Split $\mathbf{x}$ into $\mathbf{x}_{MSB}$, $\mathbf{x}_{LSB}$
\State $y_{est} \leftarrow \mathbf{x}_{MSB} \mathbf{w}_{MSB}$ \Comment{INT4 inner product}
\If{$y_{est} < \tau_{FFN1}$}
\LineComment{Result in EAZ; skip LSB computations}
\State $y \leftarrow y_{est}$
\Else
\LineComment{Fetch LSBs and evaluate residual partial products}
\State $y \leftarrow \mathbf{x} \mathbf{w}$ \Comment{Hardware executes INT8-INT4 recovery}
\EndIf
\State \Return $f_{GELU}(y)$
\end{algorithmic}
\end{algorithm}

\subsection{Threshold Determination}
\begin{figure}[t]
\centering
\includegraphics[width=0.37\textwidth]{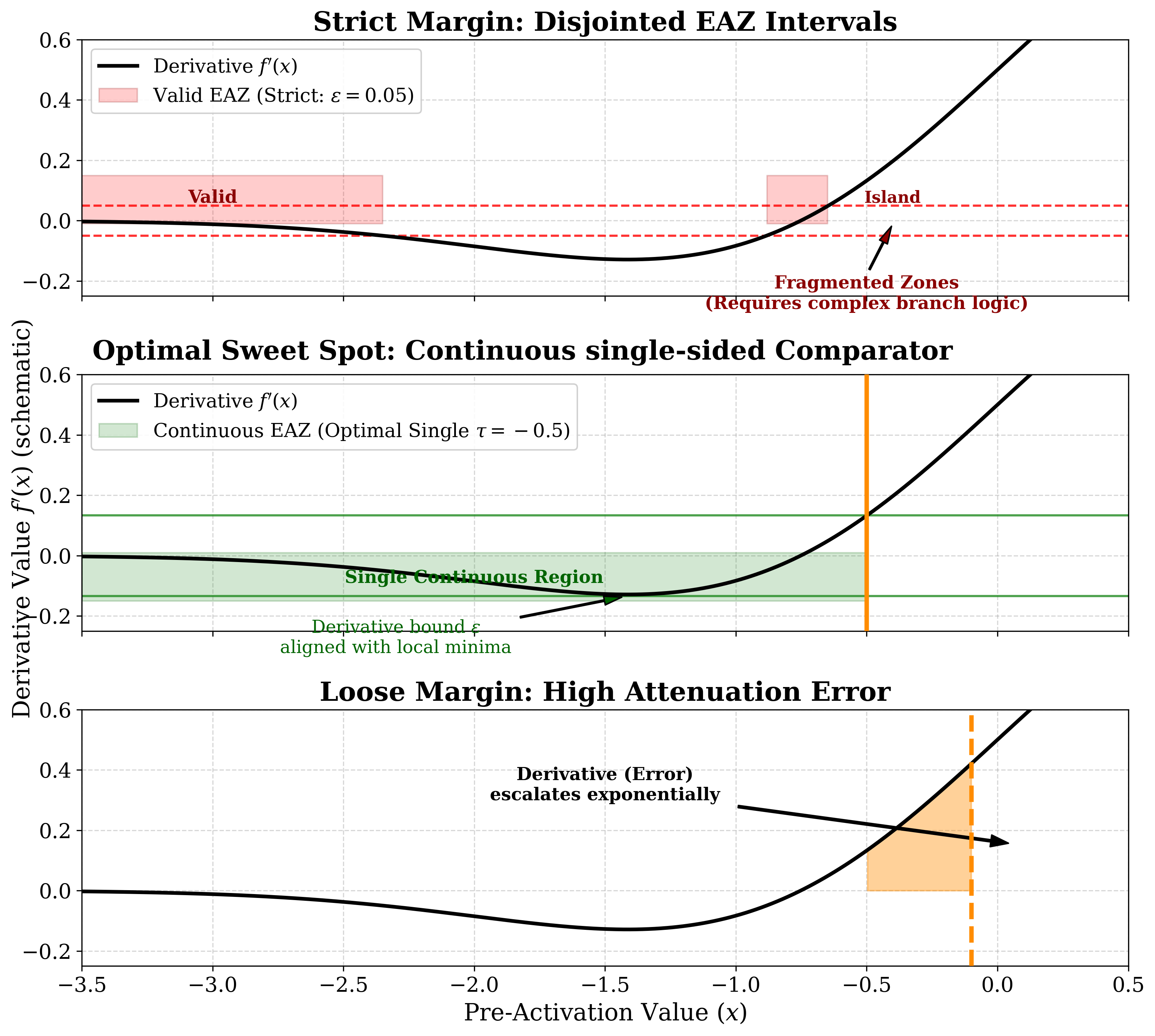}
\caption{EAZ boundary determination across varying error margins ($\epsilon$). }
\label{fig:threshold}
\end{figure}

The static threshold $\tau_{FFN1}$ dictates the critical trade-off between computational savings, model accuracy, and hardware complexity. Our objective is to bind the absolute derivative $|f'(x)|$ within a small margin $\epsilon$ to formally define the EAZ boundaries. As illustrated in Fig.\ref{fig:threshold}, varying $\epsilon$ presents distinct implications:

\begin{enumerate}
\item Strict Margin (e.g., $\epsilon = 0.05$): While minimizing unattenuated errors, it fragments the valid EAZ into disjoint intervals (e.g., $(-\infty, -1.6) \cup (-0.5, -0.3)$), necessitating complex branching logic.

\item Hardware-Friendly Sweet Spot ($\epsilon = 0.13$): By aligning $\epsilon$ with the local minimum of the negative derivative ($\approx -0.12$), we secure a single continuous EAZ. This allows a highly efficient comparison ($x < -0.5$) that guarantees at least an $7.7\times$ ($1/0.13$) error attenuation.

\item Loose Margin ($\tau_{FFN1} > -0.5$): Shifting the threshold rightward yields severe diminishing returns. The derivative (error) escalates, and fewer operands exist in this right-tail region to offer meaningful computational savings.

\end{enumerate}

Therefore, $\tau_{FFN1} = -0.5$ emerges as the optimal mathematical and statistical sweet spot for GELU. Importantly, this threshold determination methodology—aligning the error margin with the local derivative minimum to balance hardware efficiency and accuracy—is highly generalizable and can be directly applied to determine the EAZ for other smooth activation functions.

\subsection{Extension to FFN2}

\begin{figure}[t]
\centering
\includegraphics[width=0.4\textwidth]{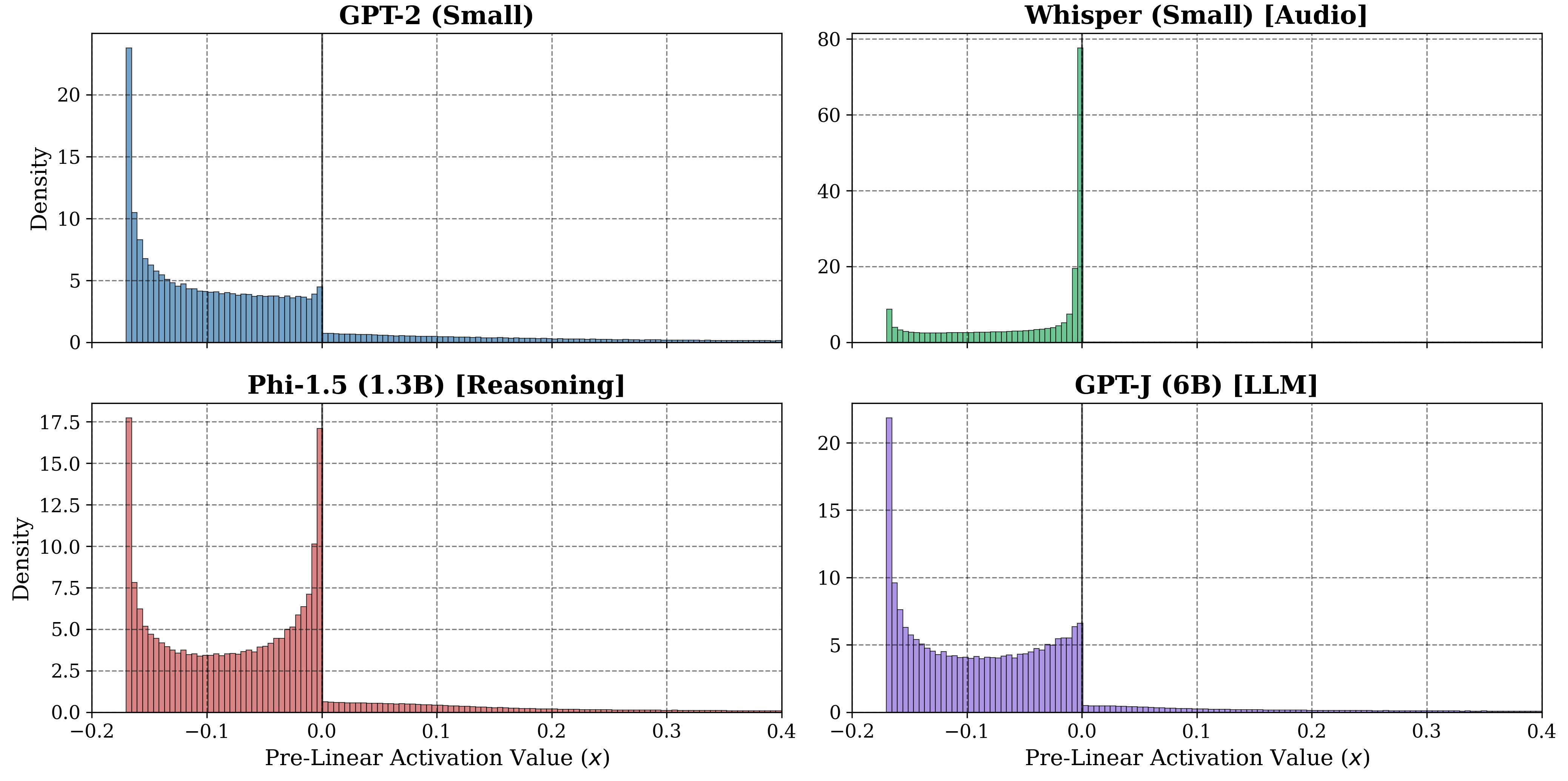}
\caption{FFN2 input activation distribution across models.}
\label{fig:ffn2_input}
\end{figure}

While FFN1 leverages the error attenuation of subsequent GELU activations, the FFN2 takes these GELU-like functions outputs directly as inputs. As illustrated in Fig.\ref{fig:ffn2_input}, pre-linear activations heavily concentrate around zero. Since these small-magnitude activations contribute minimally to the dot product, we introduce an activation-magnitude gating scheme for FFN2. Unlike FFN1, which gates precision based on partial sums, FFN2 directly assesses the input activation $x_{act}$. If the magnitude $|x_{act}|$ falls below a dynamic threshold $\tau_{FFN2}$, the inner product is computed using only INT4 weights; otherwise, it utilizes full INT8 precision.To exploit the depth-wise redundancy of Transformers, we schedule $\tau_{FFN2}$ through a linear relaxation strategy. By applying a strict boundary ($\tau_{min}$) to sensitive shallow layers and linearly relaxing it up to $\tau_{max}$ for highly-redundant deep layers, this design maximizes INT4 utilization while seamlessly adapting to diverse models with strictly lossless performance.

\section{Hardware Implementation}
To translate the theoretical reductions into physical savings, we propose hardware-friendly execution techniques compatible with standard dense arrays. The execution scheme relies on a heterogeneous processing design comprising a dedicated low-precision (INT4) PE-Low array and a high-precision (INT8) PE-High array, managed by lightweight threshold logic. These techniques seamlessly adapt to the drastic differences in inference phases: token-by-token generation (e.g., autoregressive decoding) operates as a GEMV, while batched processing (e.g., Transformer encoding or prompt prefill) operates as a GEMM.

\begin{figure}[htbp]
\centering
\includegraphics[width=0.35\textwidth]{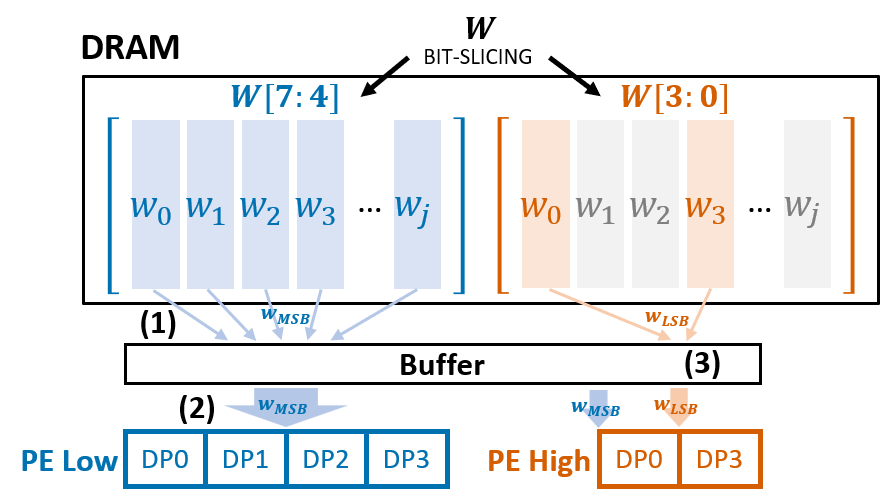}
\caption{Bit-slice fetching mechanism for the GEMV engine (DP denotes Dot Product).}
\label{fig:gemv_flow}
\end{figure}

\subsection{GEMV}

During token-by-token generation, FFN1 operates as a severely memory-bound GEMV. Because each scalar output depends on a distinct weight column, we introduce a Bit-Slice Fetching mechanism to directly reduce external memory access (EMA). As depicted in Fig. \ref{fig:gemv_flow}, the weight matrices are physically separated into MSB and LSB slices within the DRAM.

The conditional execution proceeds as follows: (1) The hardware first reads and buffers all weight MSBs ($\mathbf{w}_{MSB}$) into the SRAM. (2) The dedicated 4-bit MAC units (PE-Low) evaluate the INT4 estimates. Based on the EAZ threshold evaluation of these partial sums, the memory controller generates a sparse read mask. (3) For elements that fall within the EAZ, the hardware completely skips fetching the corresponding LSB weight columns, effectively reducing the FFN1 EMA, and entirely bypasses the subsequent high-precision inner product computations. For the remaining elements requiring full precision, only the essential high-precision weights ($\mathbf{w}_{LSB}$) are read and routed to the PE-High array to complete the residual computation.

For the FFN2 layer, a similar bit-slice fetching mechanism is applied. However, since the precision is directly determined by the scalar input activation magnitude prior to the inner product calculation, the weight matrices are arranged by rows instead of columns. This layout enables an efficient, activation-driven sparse fetching of the required LSB weight rows.

\subsection{GEMM}

Conversely, batched processing stages utilize GEMMs with high weight reuse. To exploit our mixed-precision scheme without disrupting the dense execution pipeline, we implement clock and data gating within the PE-High array. When a partial sum falls into the EAZ (or an FFN2 input meets the threshold), the control logic dynamically gates the corresponding high-precision computational paths. This straightforward approach effectively suppresses redundant switching activities, achieving massive dynamic energy savings.

\begin{table*}[t]
\centering
\caption{Overall Performance and Hardware Efficiency of the Dual-Stage Mixed-Precision Engine}
\label{tab:main_results}
\resizebox{\textwidth}{!}{%
\begin{tabular}{@{}l c c | ccc | ccc @{}}
\toprule
\multirow{2}{*}{\textbf{Model (Task / Metric)}} & \multirow{2}{*}{\shortstack[c]{\textbf{Baseline}\\\textbf{(INT8)}}} & \multirow{2}{*}{\shortstack[c]{\textbf{Static INT4}\\\textbf{Metric ($\Delta$\%)}}} & \multicolumn{3}{c|}{\textbf{Stage-1 (FFN1 Mix-precision)}} & \multicolumn{3}{c}{\textbf{Dual-Stage (FFN1+2 Mix-precision)}} \\ \cmidrule(lr){4-6} \cmidrule(l){7-9} 
 & & & \textbf{Metric ($\Delta$\%)} & \textbf{FFN1 INT4} & \textbf{Norm. MACs} & \textbf{Metric ($\Delta$\%)} & \textbf{FFN2 INT4} & \textbf{Norm. MACs} \\ \midrule

\textbf{GPT-2 Small} (WikiText-2 / PPL) & 26.39 & 31.37 {\color{red}(+18.87\%)} & 26.52 (+0.49\%) & 67.2\% & \textbf{0.75$\times$} & 27.23 (+3.18\%) & 42.4\% & \textbf{0.59$\times$} \\ \midrule

\textbf{Whisper-Clean} (LibriSpeech / WER) & 5.02\% & 5.24\% {\color{red}(+4.38\%)} & 5.04\% (+0.40\%) & 93.4\% & \textbf{0.65$\times$} & 4.95\% (-1.39\%) & 68.8\% & \textbf{0.39$\times$} \\ \midrule

\textbf{Whisper-Other} (LibriSpeech / WER) & 10.29\% & 11.02\% {\color{red}(+7.09\%)} & 10.25\% (-0.39\%) & 93.3\% & \textbf{0.65$\times$} & 10.16\% (-1.23\%) & 74.4\% & \textbf{0.39$\times$} \\ \midrule

\textbf{Phi-1.5 1.3B} (WikiText-2 / PPL) & 19.28 & 19.74 {\color{red}(+2.39\%)} & 19.32 (+0.21\%) & 78.5\% & \textbf{0.71$\times$} & 19.34 (+0.31\%) & 59.7\% & \textbf{0.48$\times$} \\ \midrule

\textbf{GPT-J 6B} (WikiText-2 / PPL) & 8.04 & 8.29 {\color{red}(+3.11\%)} & 8.05 (+0.12\%) & 80.5\% & \textbf{0.70$\times$} & 8.06 (+0.25\%) & 51.9\% & \textbf{0.50$\times$} \\ \bottomrule
\end{tabular}%
}
\vspace{1ex}
\\[0.3ex]
{\raggedright \small \textit{Note:} The metric change ($\Delta$\%) is calculated relative to the INT8 Baseline. Normalized MACs reflect the total equivalent Multiply-Accumulate operations across FFN1 and FFN2 layers, evaluated as 1 INT8 MAC = 4 INT4 MACs. The baseline is normalized to $1.0\times$. \par}
\end{table*}

\section{Experimental Result}

\begin{table}[ht]
\centering
\caption{Ablation Study of FFN1 Threshold ($\tau$) on GPT-2}
\label{tab:gpt2_threshold}
\resizebox{0.7\columnwidth}{!}{%
\begin{tabular}{@{}lccc@{}}
\toprule
\textbf{Configuration} & \textbf{Low Prec. Ratio} & \textbf{PPL} & \textbf{$\Delta$ PPL} \\ \midrule
Baseline (INT8) & 0.0\% & 26.39 & -- \\ \midrule
$\tau = -0.3$ & 74.3\% & 26.56 & +0.17 \\
$\tau = -0.4$ & 70.8\% & 26.54 & +0.15 \\
\textbf{$\tau = -0.5$ (Optimal)} & \textbf{67.2\%} & \textbf{26.52} & \textbf{+0.13} \\
$\tau = -0.6$ & 63.5\% & 26.52 & +0.13 \\ \midrule
Static INT4 & 100.0\% & 28.67 & +2.28 \\ \bottomrule
\end{tabular}%
}
\end{table}

\subsection{Validation of EAZ Threshold for FFN1}

To validate the theoretical EAZ boundary, we perform an ablation study on GPT-2 (Table \ref{tab:gpt2_threshold}). Compared to other evaluated $\tau$ configurations, $\tau = -0.5$ emerges as the optimal sweet spot. Aligning perfectly with our derivative-based analysis, it achieves the best balance by successfully bypassing 67.2\% of high-precision operations with a minimal PPL penalty of only +0.13, vastly outperforming naive Static INT4 quantization (+2.28 PPL).

\subsection{Algorithmic Efficacy and Trade-off Analysis}

To demonstrate the generalizability of our approach, we evaluated the proposed mixed-precision scheme across diverse architectures and scales. Table \ref{tab:main_results} summarizes the performance of the Stage-1 (FFN1 Mix) and Dual-Stage (FFN1+2 Mix).

Across all evaluated models, FFN1 safely executes 67\% to 93\% of its computations in low precision. This yields a significant 0.65$\times$ to 0.75$\times$ overall MAC reduction while maintaining nearly identical accuracy to the INT8 baseline.

Extending the INT4 operations to FFN2 further drops the equivalent normalized MACs to 0.39$\times$ to 0.59$\times$. While smaller models (e.g., GPT-2) exhibit minor sensitivity, robust large-scale models such as GPT-J (6B) and Whisper entirely absorb the quantization noise. In fact, Whisper effectively achieves lossless performance, fully validating the architecture for state-of-the-art deployments.

\begin{figure}[htbp]
\centering
\includegraphics[width=0.42\textwidth]{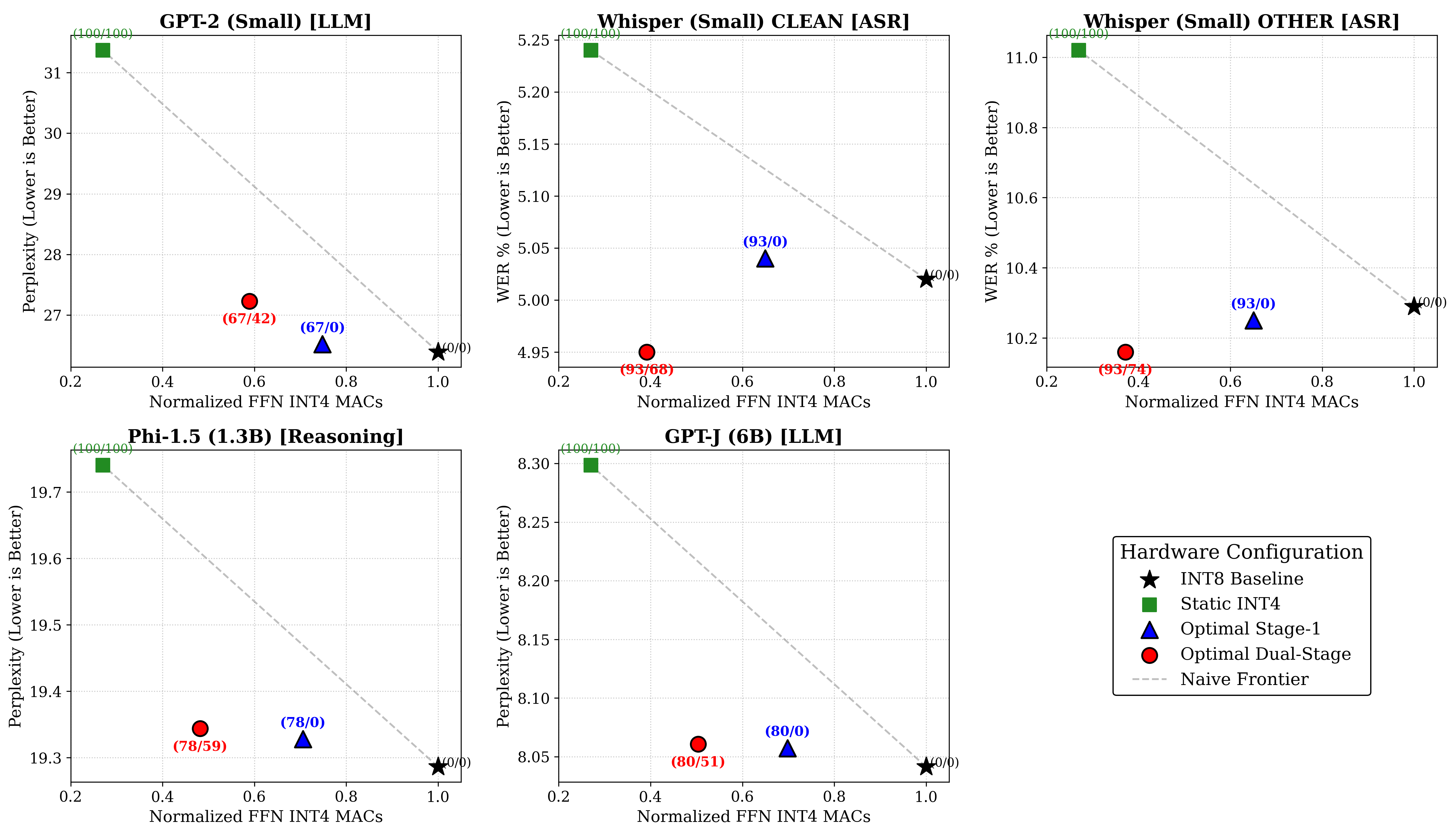}
\caption{Hardware Cost vs. Accuracy Trade-off. The ideal operating point is the bottom-left corner. }
\label{fig:hardware_tradeoff}
\end{figure}

Fig. \ref{fig:hardware_tradeoff} illustrates the hardware cost versus accuracy trade-off. For all evaluated models, both our Stage-1 and Dual-Stage configurations consistently fall significantly below the naive linear interpolation frontier (dashed line). This proves our techniques intelligently bypass mathematically inconsequential computations, approaching the ideal bottom-left target (low compute, zero degradation).

\subsection{Hardware Efficiency and Savings}

Table \ref{tab:hw_efficiency} summarizes the system-level impact of our proposed hardware techniques on PE power and EMA (decoding stage).

By dynamically gating high-precision computation, PE power drops to 0.6$\times$ to 0.8$\times$ compared to the INT8 baseline. This translates to a profound 1.24$\times$ to 1.67$\times$ enhancement in PE power efficiency.

During decoding, our bit-slice fetching mechanism dynamically prunes unnecessary DRAM reads for LSB weights. This achieves a substantial 27.25\% to 40.25\% reduction in the FFN's EMA, effectively mitigating memory bandwidth bottlenecks.

\begin{table}[h]
\centering
\caption{Hardware Efficiency Gains across Evaluated Models}
\label{tab:hw_efficiency}
\resizebox{0.9\columnwidth}{!}{%
\begin{tabular}{@{}lcc@{}}
\toprule
\textbf{Model} &  \textbf{PE Power Efficiency} & \textbf{FFN's EMA Reduction (decoding)} \\ \midrule
GPT-2 (Small) &  \textbf{1.24$\times$} & 27.23\% \\
Phi-1.5 (1.3B) &  \textbf{1.31$\times$} & 29.74\% \\
GPT-J (6B) &  \textbf{1.40$\times$} & 33.02\% \\
Whisper (Small) & \textbf{1.67$\times$} & 40.28\% \\ \bottomrule
\end{tabular}%
}
\end{table}

\section{Conclusion}
In this paper, we propose a novel dynamic mixed-precision scheme tailored for FFNs of Transformer. By exploiting the inherent error-attenuating properties of GELU-like smooth activation functions, our method safely bypasses a massive amount of high-precision computations. Extensive evaluations demonstrate that this approach significantly reduces computational overhead and memory access while maintaining near-lossless model accuracy. Crucially, these hardware-friendly optimization techniques are completely orthogonal to existing sparse architectures, ensuring they can be widely and seamlessly integrated into future deep learning accelerators.

\bibliographystyle{IEEEtran}
\bibliography{citation}

\begin{thebibliography}{1}
\providecommand{\url}[1]{#1}
\csname url@samestyle\endcsname
\providecommand{\newblock}{\relax}
\providecommand{\bibinfo}[2]{#2}
\providecommand{\BIBentrySTDinterwordspacing}{\spaceskip=0pt\relax}
\providecommand{\BIBentryALTinterwordstretchfactor}{4}
\providecommand{\BIBentryALTinterwordspacing}{\spaceskip=\fontdimen2\font plus
\BIBentryALTinterwordstretchfactor\fontdimen3\font minus
  \fontdimen4\font\relax}
\providecommand{\BIBforeignlanguage}[2]{{%
\expandafter\ifx\csname l@#1\endcsname\relax
\typeout{** WARNING: IEEEtran.bst: No hyphenation pattern has been}%
\typeout{** loaded for the language `#1'. Using the pattern for}%
\typeout{** the default language instead.}%
\else
\language=\csname l@#1\endcsname
\fi
#2}}
\providecommand{\BIBdecl}{\relax}
\BIBdecl

\bibitem{mirzadeh2023}
I.~Mirzadeh, K.~Alizadeh, S.~Mehta, C.~C.~D. Mundo, O.~Tuzel, G.~Samei,
  M.~Rastegari, and M.~Farajtabar, ``Re{LU} strikes back: Exploiting activation
  sparsity in large language models,'' in \emph{The Twelfth International
  Conference on Learning Representations (ICLR)}, 2024.

\bibitem{lee2024cats}
D.~Lee, J.~Lee, G.~Zhang, M.~Tiwari, and A.~Mirhoseini, ``{CATS}: Context-aware
  thresholding for sparsity in large language models,'' in \emph{First
  Conference on Language Modeling}, 2024.

\bibitem{predictionbase}
M.~Song, J.~Zhao, Y.~Hu, J.~Zhang, and T.~Li, ``Prediction based execution on
  deep neural networks,'' in \emph{2018 ACM/IEEE 45th Annual International
  Symposium on Computer Architecture (ISCA)}, 2018, pp. 752--763.

\bibitem{snapea}
V.~Akhlaghi, A.~Yazdanbakhsh, K.~Samadi, R.~K. Gupta, and H.~Esmaeilzadeh,
  ``Snapea: Predictive early activation for reducing computation in deep
  convolutional neural networks,'' in \emph{2018 ACM/IEEE 45th Annual
  International Symposium on Computer Architecture (ISCA)}, 2018, pp. 662--673.

\bibitem{spatten}
H.~Wang, Z.~Zhang, and S.~Han, ``Spatten: Efficient sparse attention
  architecture with cascade token and head pruning,'' in \emph{2021 IEEE
  International Symposium on High-Performance Computer Architecture (HPCA)},
  2021, pp. 97--110.

\bibitem{latte}
J.-P. Wang, M.-G. Lin, and A.-Y.~A. Wu, ``Latte: Low-precision approximate
  attention with head-wise trainable threshold for efficient transformer,'' in
  \emph{2024 IEEE 6th International Conference on AI Circuits and Systems
  (AICAS)}, 2024, pp. 208--212.

\bibitem{Olive}
C.~Guo, J.~Tang, W.~Hu, J.~Leng, C.~Zhang, F.~Yang, Y.~Liu, M.~Guo, and Y.~Zhu,
  ``Olive: Accelerating large language models via hardware-friendly
  outlier-victim pair quantization,'' in \emph{Proceedings of the 50th Annual
  International Symposium on Computer Architecture}, ser. ISCA '23.\hskip 1em
  plus 0.5em minus 0.4em\relax Association for Computing Machinery, 2023.

\end{thebibliography}
\end{document}